\documentclass[11pt]{article}
\usepackage{indentfirst}
\usepackage{float}

\usepackage[utf8]{inputenc}
\usepackage{amsmath}
\usepackage{amssymb}
\usepackage{amsthm}
\usepackage{cite}
\usepackage{braket}
\usepackage{booktabs}
\usepackage{array}
\usepackage{arydshln}
\usepackage{xcolor}
\usepackage{bm}
\usepackage{tikz}
\usetikzlibrary{positioning,arrows.meta}

\newtheorem{theorem}{Theorem}

\newtheorem{lemma}{Lemma}
\newtheorem{proposition}{Proposition}
\newtheorem{remark}{Remark}
\theoremstyle{definition}

\newcommand\blfootnote[1]{%
  \begingroup
  \renewcommand\thefootnote{}\footnote{#1}%
  \addtocounter{footnote}{-1}%
  \endgroup
}

\newcommand{\cA}{\mathcal{A}}
\newcommand{\cB}{\mathcal{B}}
\newcommand{\cC}{\mathcal{C}}

\newcommand{\cM}{\mathcal{M}}

\newcommand{\bV}{\mathbf{V}}
\newcommand{\bK}{\mathbf{K}}

\newcommand{\bM}{\mathbf{M}}
\newcommand{\bI}{\mathbf{I}}

\newcommand{\bT}{\mathbf{T}}
\newcommand{\bG}{\mathbf{G}}
\newcommand{\bOm}{\boldsymbol{\Omega}}

\newcommand{\iu}{i}

\DeclareMathOperator{\Tr}{Tr}

\title{Which Classical Entropy Inequalities Hold for Quantum States?\\ A Five-Party Counterexample and the Pure Gaussian Cone}
\author{Hua Sun}
\date{}

\begin{document}
\maketitle

\blfootnote{
Hua Sun (email: hua.sun@unt.edu) is with the Department of Electrical Engineering at the University of North Texas.}

\begin{abstract}
We study which balanced inequalities of classical entropy, those whose coefficients over the sets containing each party sum to zero, hold for quantum entropy. Classical and quantum entropy share strong subadditivity and differ in their remaining basic inequality, monotonicity classically and weak monotonicity quantumly. Conditioning on the purifying party of a coherently purified classical distribution turns its entropy vector into the polymatroid dual, up to a modular term. Hence a classical distribution whose dual violates the Zhang--Yeung inequality gives a pure five-party quantum state that violates the Zhang--Yeung inequality conditioned on its fifth party. This answers negatively the question of Cadney, Linden and Winter whether every balanced classical inequality holds for quantum entropy. For bosonic Gaussian states, we show that complement symmetry and the balanced inequalities of classical Gaussian vectors describe the closed convex cone generated by pure Gaussian R\'enyi-2 entropy vectors. The dual Zhang--Yeung inequality holds for all jointly Gaussian vectors but fails for general differential entropy at four parties, disproving a conjecture recorded by Lami, Hirche, Adesso and Winter that the two have the same linear entropy inequalities.
\end{abstract}

\allowdisplaybreaks
\emergencystretch=3em
\section{Introduction}\label{sec:intro}

\subsection{The question}\label{sec:intro_question}

For an $N$-party state, let $H(\cA)$ be the entropy of the reduced state on a set $\cA$ of parties. The set function $\cA\mapsto H(\cA)$ is its \emph{entropy vector}. Which linear inequalities $\langle\boldsymbol c,H\rangle=\sum_{\cA}c_{\cA}H(\cA)\ge0$, with coefficient vector $\boldsymbol c$, hold throughout a class of states is a basic question of classical and quantum information theory \cite{zhang98,pippenger03}. Here $H$ is Shannon entropy for a classical distribution and von Neumann entropy for a quantum state. An inequality is \emph{balanced} if $\sum_{\cA\ni j}c_{\cA}=0$ for each party $j$. Adding a \emph{modular} function $\cA\mapsto\sum_{j\in\cA}a_j$, given by one real number $a_j$ for each party $j$, to $H$ does not change $\langle\boldsymbol c,H\rangle$ when $\boldsymbol c$ is balanced, so it cannot invalidate a balanced inequality.

\subsubsection*{Basic inequalities}

We compare classes of states, first all classical distributions with all quantum states and later structured classes such as CSS and Gaussian states, through their \emph{H representations}: descriptions of the closed convex cone generated by the entropy vectors of a class, that is, the closure of the set of their nonnegative combinations, by all homogeneous linear inequalities valid on it. These inequalities act on set functions $s$, real functions on the subsets of $[N]$, of which an entropy vector is one. With normalization $s(\emptyset)=0$ understood, the basic inequalities are
\[
\begin{array}{ll}
\text{Classical:}&\text{strong subadditivity (SSA) and monotonicity (MO)},\\
\text{Quantum:}&\text{strong subadditivity (SSA) and weak monotonicity (WMO)}.
\end{array}
\]
For disjoint $\cA,\cB,\cC$, SSA requires
\[
s(\cA\cup\cC)+s(\cB\cup\cC)-s(\cC)-s(\cA\cup\cB\cup\cC)\ge0.
\]
Its coefficients sum to zero for every party: a party in $\cA$ or $\cB$ appears with $+1$ and $-1$, and a party in $\cC$ with $+1,+1,-1,-1$. So SSA, the nonnegativity of conditional mutual information, is balanced. Writing $s(\cB\mid \cA)=s(\cA\cup\cB)-s(\cA)$, MO requires $s(\cB\mid \cA)\ge0$, the nonnegativity of conditional entropy, whereas WMO requires $s(\cC\mid \cA)+s(\cC\mid \cB)\ge0$; neither is balanced. The \emph{basic cones}, called the Shannon cone and the von Neumann cone in~\cite{lindenwinter05,cadney12}, are
\[
\Gamma_N=\bigl\{s:\ s(\emptyset)=0,\quad\mathrm{SSA},\quad\mathrm{MO}\bigr\},\qquad
\Sigma_N=\bigl\{s:\ s(\emptyset)=0,\quad\mathrm{SSA},\quad\mathrm{WMO}\bigr\}.
\]
Both imply nonnegativity: MO with $\cA=\emptyset$ gives $s(\cB)\ge0$, and WMO with $\cA=\cB=\emptyset$ gives $2s(\cC)\ge0$.

\subsubsection*{The classical H representation}

An inequality is \emph{nonbasic} if it is not implied by the basic inequalities of the class under discussion.\footnote{In classical information theory, such inequalities are called non-Shannon inequalities. There is no standard corresponding term in the quantum setting; we use nonbasic to refer to both classical and quantum inequalities beyond their respective basic inequalities.} Let $\overline{\Gamma}{}^{*}_N$ and $\overline{\Sigma}{}^{*}_N$ be the closed convex cones generated by finite-alphabet classical entropy vectors and finite-dimensional quantum entropy vectors, respectively; $\Gamma$ and $\Sigma$ refer to classical and quantum entropy, the star to entropy vectors and the bar to closure. Superscripts name structured classes, such as $\mathrm G$ for Gaussian, $\mathrm L$ for linear ranks and $\mathrm{CSS}$ for CSS states, and $\mathrm{pure}$ marks pure states. For these classes the closed convex cones are defined directly, so the star and bar are omitted. Thus $\overline{\Gamma}{}^{*}_N\subseteq\Gamma_N$ and $\overline{\Sigma}{}^{*}_N\subseteq\Sigma_N$. A coefficient vector $\boldsymbol c$ is \emph{classical-valid} if $\langle\boldsymbol c,s\rangle\ge0$ for every $s\in\overline{\Gamma}{}^{*}_N$, and \emph{quantum-valid} if the same holds on $\overline{\Sigma}{}^{*}_N$.

Chan's balancing theorem \cite{chan03} gives the exact classical H representation
\begin{equation}\label{eq:classical_H}
\overline{\Gamma}{}^{*}_N=\left\{s:\begin{array}{l}
s(\emptyset)=0,\quad \mathrm{SSA},\quad\mathrm{MO},\\
\langle\boldsymbol c,s\rangle\ge0\ \text{for every balanced nonbasic classical-valid }\boldsymbol c
\end{array}\right\}.
\end{equation}
The basic balanced inequalities, including SSA, are already included in the first line. For $N\ge4$, the second line contains Zhang--Yeung and infinitely many further nonbasic inequalities \cite{zhang98,matus07}. Thus balance is a coefficient property; it does not by itself mean nonbasic.

Representation~\eqref{eq:classical_H} is implicit. For $N\ge4$, its second line ranges over infinitely many coefficient vectors $\boldsymbol c$, and they are not all known; the cone $\overline{\Gamma}{}^{*}_N$ is not polyhedral, so no finite list suffices \cite{matus07}. Finding all such $\boldsymbol c$ is hard, and we do not attempt it. The representation is used here for its structure: the additional inequalities needed in this representation can all be chosen balanced, so they are unaffected by modular terms. Representations of the form~\eqref{eq:classical_H} are the framework in which we present our results.

\subsubsection*{A linear precedent}

Before turning to general quantum states, the class of linear ranks shows that a representation of the form~\eqref{eq:classical_H} can carry over from classical to quantum exactly. Let $\bG$ be a $k\times n$ matrix of rank $k$ over a finite field $\mathbb F_q$, whose $n$ columns are partitioned among the parties, and let $\bG_{\cA}$ be the submatrix formed by the columns of the parties in $\cA$. Let $\boldsymbol w$ be a uniformly random row vector in $\mathbb F_q^k$, and let party $j$ observe the row vector $\boldsymbol w\bG_{\{j\}}$. In units of $\log q$, the entropy vector is the rank function $r(\cA)=\operatorname{rank}\bG_{\cA}$, so $r([N])=k$. Its quantum counterpart is the CSS state
\[
\frac{1}{\sqrt{q^{k}}}\sum_{\boldsymbol w\in\mathbb F_q^k}\ket{\boldsymbol w\bG},
\qquad H(\cA)=r(\cA)+r(\cA^c)-k,
\]
in which party $j$ holds the qudits, of dimension $q$, indexed by its columns. This entropy formula is well known; in exactly this rank form it appears in~\cite[Lemma~1]{sun25mds}. CSS states are the states associated with CSS quantum error-correcting codes \cite{calderbankshor96,steane96}, and they achieve the capacity of distributed quantum storage in several settings \cite{sunjafar25storage,sunjafar25erasure}.

The closed convex cones generated by rank functions and by the entropy vectors of pure CSS states have representations of the form~\eqref{eq:classical_H} with the same balanced family, the balanced rank inequalities: together with monotonicity they describe the rank cone, and together with complement symmetry the pure CSS cone. Only the basic inequalities change, while the balanced family is kept. Appendix~\ref{app:css} proves the two representations. The quantum question asks whether the same pattern holds for general states, and the Gaussian result below gives a second instance of it.

\subsubsection*{The quantum question}

For general quantum states the question concerns~\eqref{eq:classical_H} itself. For at most three parties the quantum basic cone is exact, $\overline{\Sigma}{}^{*}_N=\Sigma_N$ for $N\le3$ \cite{pippenger03}; whether this holds for larger $N$ is open \cite{cadney12}. Given that MO fails, the question is whether replacing MO by WMO in~\eqref{eq:classical_H}, while keeping the additional balanced classical inequalities, still gives a valid outer description of the quantum cone:
\begin{equation}\label{eq:quantum_question}
\overline{\Sigma}{}^{*}_N\overset{?}{\subseteq}\left\{s:\begin{array}{l}
s(\emptyset)=0,\quad\mathrm{SSA},\quad\mathrm{WMO},\\
\langle\boldsymbol c,s\rangle\ge0\ \text{for every balanced nonbasic classical-valid }\boldsymbol c
\end{array}\right\}.
\end{equation}

Cadney, Linden and Winter asked whether every balanced classical entropy inequality holds for quantum entropy \cite{cadney12}, which is the inclusion~\eqref{eq:quantum_question}; Walter also listed the determination of these inequalities as an open problem \cite[Problem~7.5]{walter14}. If the inclusion held, classical and quantum entropy would have the same balanced inequalities, since every quantum-valid inequality is classical-valid. We say that a classical inequality \emph{transfers} to a class of states if it holds for their entropy vectors; thus~\eqref{eq:quantum_question} asks whether every balanced classical inequality transfers to all quantum states. Since every classically basic balanced inequality follows from SSA, the nonbasic balanced family is the unresolved part of that transfer question.\footnote{A classically basic valid inequality can be written as a nonnegative combination of elemental conditional mutual informations and conditional entropies \cite{yeung97}. Conditional mutual information is balanced, whereas an elemental conditional entropy $H(j\mid [N]\setminus\{j\})$ has balance coefficient one at party $j$ and zero at the other parties. In a balanced combination, every coefficient of these conditional entropies is therefore zero; see also \cite{chan03}.}

\subsection{The answers}\label{sec:intro_answers}

\subsubsection*{General states: a five-party counterexample}

For general states, the inclusion~\eqref{eq:quantum_question} fails, already at five parties:
\[
\overline{\Sigma}{}^{*}_5\not\subseteq\left\{s:\begin{array}{l}
s(\emptyset)=0,\quad\mathrm{SSA},\quad\mathrm{WMO},\\
\langle\boldsymbol c,s\rangle\ge0\ \text{for every balanced nonbasic classical-valid }\boldsymbol c
\end{array}\right\}.
\]
A pure five-party state satisfies all the basic inequalities but violates an inequality from the second line: the Zhang--Yeung inequality~\cite{zhang98} with every term conditioned on the fifth party. The state is a coherent purification of a classical four-variable distribution found by Wu, Liu and Kang~\cite{wlk23}. Conditioning on the purifier turns the quantum entropies of the purified state into those of the polymatroid dual of the classical distribution, up to a modular term, and the polymatroid dual of their distribution violates Zhang--Yeung (Section~\ref{sec:counterexample}). Whether ordinary four-party Zhang--Yeung holds for quantum entropy remains open.

\subsubsection*{Gaussian states: the exact pure R\'enyi-2 cone}

For Gaussian states, classical and quantum entropies are closely matched. Classical Gaussian entropies are half log-determinants of scaled covariance blocks, $H(X_{\cA})=\frac12\log\det(2\pi e\,\bK_{\cA})$, and for entropies a bosonic Gaussian state is determined by a covariance matrix whose principal submatrices give its marginals. Bosonic Gaussian states model optical communication, harmonic oscillators and quadratic many-body systems \cite{braunstein05,weedbrook12,serafini17,eisert10}. For these states the R\'enyi-2 entropy $H_2(\rho)=-\log\Tr\rho^2$ is especially convenient: it depends only on the covariance matrix, through $H_2(\cA)=\frac12\log\det(2\bV_{\cA})$ (Section~\ref{sec:bosons}), and it satisfies SSA on Gaussian states. For these reasons it underlies Gaussian measures of correlation and entanglement \cite{ags12,lami17}.

Let $\Gamma^{\mathrm G}_N$ be the closed convex cone generated by the entropy vectors of classical Gaussian vectors, and call $\boldsymbol c$ Gaussian-valid if $\langle\boldsymbol c,s\rangle\ge0$ for every $s\in\Gamma^{\mathrm G}_N$. Every such $\boldsymbol c$ is balanced, and every balanced classical-valid $\boldsymbol c$ is Gaussian-valid \cite{chan03}. Let $\Sigma^{\mathrm G}_{N,2}$ and $\Sigma^{\mathrm G,\mathrm{pure}}_{N,2}$ be the closed convex cones generated by the R\'enyi-2 entropy vectors $H_2$ of all and of pure bosonic Gaussian states, respectively; we call $\Sigma^{\mathrm G,\mathrm{pure}}_{N,2}$ the \emph{pure cone}.

We show that the pure cone has an exact characterization:
\[
\Sigma^{\mathrm G,\mathrm{pure}}_{N,2}=\left\{s:\begin{array}{l}
s(\emptyset)=0,\quad s(\cA)=s(\cA^c)\ \text{for every }\cA,\\
\langle\boldsymbol c,s\rangle\ge0\ \text{for every Gaussian-valid }\boldsymbol c
\end{array}\right\}.
\]
As for pure CSS states, complement symmetry together with the balanced inequalities of the corresponding classical class determines the pure cone. Mixed states follow by restriction, since every Gaussian state of $N-1$ parties has a pure Gaussian purification with an $N$th party:
\[
\Sigma^{\mathrm G}_{N-1,2}=\bigl\{s:\ \text{the extension of $s$ to $[N]$ by complement symmetry lies in }\Gamma^{\mathrm G}_N\bigr\}.
\]
The proof uses squeezed states, whose R\'enyi-2 entropies equal half the connectivity of classical log-determinant functions exactly (Section~\ref{sec:proof_pure}).

\section{Problem statement}\label{sec:model}

\subsection{Entropy vectors and balanced inequalities}\label{sec:profiles}

There are $N$ parties, $[N]=\{1,\dots,N\}$, and $\cA,\cB,\cC$ denote subsets of $[N]$, with complement $\cA^c=[N]\setminus\cA$; for a party $j$, $j^c=[N]\setminus\{j\}$. Parties are indexed by $j\in[N]$, and small examples write them as $1,2,\dots$; in inequalities with fixed roles, such as Zhang--Yeung, and in Section~\ref{sec:counterexample}, they are named by capital letters $A,B,C,\dots$; $R$ denotes a generic purifying party (Lemma~\ref{lem:purification}), and $E$ the fifth party of the explicit witness. A party name also denotes its singleton set, and juxtaposition denotes union, for example $AB=\{A,B\}$ and $\cA R=\cA\cup\{R\}$. We work with set functions $s$ on the subsets of $[N]$ with $s(\emptyset)=0$, which are vectors indexed by the nonempty subsets; the entropy vector of a state is $s(\cA)=H(\cA)$. The \emph{closed convex cone generated} by a set of set functions is the closure of the set of their nonnegative combinations. We use $H=H_1$ unless an order is specified.

For a finite probability vector $p=(p_x)$ and a density matrix $\rho$, we use the Shannon entropy $H_1(p)=-\sum_xp_x\log p_x$ and the von Neumann entropy $H_1(\rho)=-\Tr\rho\log\rho$, with $0\log0=0$, and for Gaussian states the R\'enyi-2 entropy $H_2(\rho)=-\log\Tr\rho^2$.

A homogeneous linear inequality is written $\langle\boldsymbol c,s\rangle=\sum_{\emptyset\ne\cA\subseteq[N]}c_{\cA}\,s(\cA)\ge0$, where its \emph{coefficient vector} $\boldsymbol c=(c_{\cA})$ is indexed by the nonempty subsets.
We identify the inequality with $\boldsymbol c$ and say that $\boldsymbol c$ is \emph{valid} on a set of set functions if $\langle\boldsymbol c,s\rangle\ge0$ for every $s$ in it. A closed convex cone consists exactly of the set functions on which every coefficient vector valid on it is nonnegative \cite[Corollary~11.7.1]{rockafellar70}; in particular, two closed convex cones are equal exactly when the same coefficient vectors are valid on both. A coefficient vector $\boldsymbol c$ is balanced if $\sum_{\cA\ni j}c_{\cA}=0$ for every $j\in[N]$. A set function is \emph{modular} if $s(\cA)+s(\cB)=s(\cA\cup\cB)+s(\cA\cap\cB)$ for all $\cA,\cB$; with $s(\emptyset)=0$, this holds exactly when $s(\cA)=\sum_{j\in\cA}s(\{j\})$. Let $\cM_N$ be the space of modular functions. A balanced $\boldsymbol c$ vanishes on modular functions:
\begin{equation}\label{eq:modular}
\langle\boldsymbol c,s\rangle=\sum_{\cA}c_{\cA}\sum_{j\in\cA}s(\{j\})=\sum_js(\{j\})\sum_{\cA\ni j}c_{\cA}=0,\qquad s\in\cM_N.
\end{equation} For pairwise disjoint $\cA,\cB,\cC$, conditional mutual information $I(\cA;\cB\mid \cC)=s(\cA\cup\cC)+s(\cB\cup\cC)-s(\cC)-s(\cA\cup\cB\cup\cC)$ is balanced. We write $I(\cA;\cB)=I(\cA;\cB\mid \emptyset)$. The Zhang--Yeung inequality~\cite{zhang98}, stated for four parties $A,B,C,D$,
\begin{equation}\label{eq:zy}
2I(A;B\mid C)+I(A;C\mid B)+I(B;C\mid A)+I(A;B\mid D)+I(C;D)-I(A;B)\ge 0,
\end{equation}
is balanced. The \emph{connectivity function} of a set function $s$, standard for matroids and polymatroids \cite{oxley11}, is $\lambda_s(\cA)=s(\cA)+s(\cA^c)-s([N])$; it vanishes on modular functions. The basic inequalities SSA, MO and WMO of Section~\ref{sec:intro_question} range over pairwise disjoint sets, empty sets allowed; SSA is $I(\cA;\cB\mid \cC)\ge0$.

For pure states the \emph{pure basic inequalities} are complement symmetry, $s(\cA)=s(\cA^c)$, and SSA. Complement symmetry gives $s([N])=0$ and converts WMO into an instance of SSA. All logarithms are natural, except where entropies are explicitly given in units of $\log q$.

\subsection{Classical Gaussian vectors}\label{sec:gausscone}

A Hermitian matrix $\bM$ is \emph{positive semidefinite}, written $\bM\succeq0$, if $\boldsymbol v^*\bM\boldsymbol v\ge0$ for every complex vector $\boldsymbol v$, and \emph{positive definite}, written $\bM\succ0$, if $\boldsymbol v^*\bM\boldsymbol v>0$ for every nonzero $\boldsymbol v$. For a square matrix whose rows and columns are partitioned into party blocks in the same way, its \emph{principal submatrix} on $\cA$ is the submatrix formed by the rows and the columns of the parties in $\cA$; it is denoted by a subscript $\cA$.

For a positive definite matrix $\bM$ partitioned into party blocks, its \emph{log-determinant function} is $\ell_{\bM}(\cA)=\log\det\bM_{\cA}$, with $\ell_{\bM}(\emptyset)=0$. We write $\bK$ for classical covariance matrices and $\bV$ for quantum ones (Section~\ref{sec:bosons}); in both settings, marginals are principal submatrices. Let $\bK\succ0$ be a real matrix whose rows and columns are partitioned into $N$ blocks of sizes $d_1,\dots,d_N\ge 1$. A Gaussian vector $(X_1,\dots,X_N)$ with covariance $\bK$, and any mean, has differential entropies
\[
H(X_{\cA})=\frac12\log\det(2\pi e\,\bK_{\cA})=\frac12\ell_{2\pi e\bK}(\cA).
\]
So the Gaussian differential entropy vectors are exactly the functions $\frac12\ell_{\bK}$, as $\bK$ ranges over all positive definite matrices. Let $\Gamma^{\mathrm G}_N$ be the closed convex cone they generate, equivalently the closed convex cone generated by the log-determinant functions $\ell_{\bK}$ over all such $\bK$ and all block sizes. A coefficient vector $\boldsymbol c$ is \emph{Gaussian-valid} if $\langle\boldsymbol c,s\rangle\ge0$ for every $s\in\Gamma^{\mathrm G}_N$. Diagonal $\bK$ show that $\cM_N\subseteq\Gamma^{\mathrm G}_N$. Gaussian validity sits between two classical notions: every Gaussian-valid $\boldsymbol c$ is balanced, and every balanced classical-valid $\boldsymbol c$ is Gaussian-valid \cite{chan03}.

\subsection{Bosonic Gaussian states}\label{sec:bosons}

We use the standard covariance-matrix description of bosonic Gaussian states \cite{weedbrook12,serafini17}. Party $j$ holds $m_j\ge1$ modes; write $m=\sum_j m_j$ and $m_{\cA}=\sum_{j\in\cA}m_j$. For entropies, a Gaussian state of $m$ modes is specified by its covariance matrix $\bV$, a real symmetric $2m\times2m$ matrix with two coordinates per mode that satisfies
\begin{equation}\label{eq:physical}
\bV+\frac{\iu}{2}\bOm\succeq0,\qquad
\bOm_1=\begin{pmatrix}0&1\\-1&0\end{pmatrix},\qquad
\bOm=\bigoplus_{k=1}^m\bOm_1,
\end{equation}
where $\iu=\sqrt{-1}$ and $\oplus$ is the block-diagonal direct sum, so $\bOm$ is also $2m\times2m$. Conversely, every real symmetric $\bV$ satisfying this condition is the covariance matrix of a Gaussian state, and such a $\bV$ is positive definite. In this normalization the vacuum has $\bV=\bI/2$; some references scale $\bV$ by $2$ \cite{weedbrook12}. The reduced state on $\cA$ is Gaussian with covariance matrix the principal submatrix $\bV_{\cA}$ and symplectic form $\bOm_{\cA}$, both $2m_{\cA}\times2m_{\cA}$.

By Williamson's theorem \cite{williamson36}, $\bV=\bT\bigl(\bigoplus_{k=1}^m\nu_k\bI_2\bigr)\bT^\top$ for a real matrix $\bT$ with $\bT\bOm\bT^\top=\bOm$, which implies $\det\bT=1$, and numbers $\nu_1,\dots,\nu_m>0$, the \emph{symplectic eigenvalues} of $\bV$. Condition~\eqref{eq:physical} is equivalent to $\nu_k\ge1/2$ for every $k$, and the state is pure exactly when every $\nu_k=1/2$. Write $\nu_{\cA,k}$ for the symplectic eigenvalues of $\bV_{\cA}$. The R\'enyi-2 entropy is $H_2(\cA)=\sum_{k=1}^{m_{\cA}}\log(2\nu_{\cA,k})$ \cite{weedbrook12,serafini17}. Since $\det(2\bV_{\cA})=\prod_k(2\nu_{\cA,k})^2$, it is half a log-determinant, as for classical Gaussian vectors:
\[
H_2(\cA)=\frac12\log\det(2\bV_{\cA})=\frac12\ell_{2\bV}(\cA).
\]

Let $\Sigma^{\mathrm G}_{N,2}$ and $\Sigma^{\mathrm G,\mathrm{pure}}_{N,2}$ be the closed convex cones generated by the R\'enyi-2 entropy vectors of all and of pure $N$-party bosonic Gaussian states. Every Gaussian state of $m$ modes has a pure Gaussian purification with at most $m$ added modes \cite{weedbrook12}, which we group into one reference party. Hence restriction to sets not containing party $N$ maps $\Sigma^{\mathrm G,\mathrm{pure}}_{N,2}$ onto $\Sigma^{\mathrm G}_{N-1,2}$, and on complement-symmetric set functions its inverse is the extension by complement symmetry. Numbers of modes are finite throughout.

\section{Main results}\label{sec:results}

The first theorem concerns general quantum states.

\begin{theorem}[Failure of nonbasic balanced transfer]\label{thm:general}
\it For five parties $A,B,C,D,E$, let $Z_E\ge0$ be the Zhang--Yeung inequality~\eqref{eq:zy} with every term conditioned on $E$. This inequality is balanced, valid for all classical distributions, and not implied by the classical basic inequalities. There is a pure five-party quantum state $\Psi$, with local dimensions $3,2,2,3,10$, whose quantum entropies give $Z_E(\Psi)<0$.
\end{theorem}

Hence not every balanced classical inequality transfers to quantum entropy, and the inclusion~\eqref{eq:quantum_question} fails. Because $\Psi$ is pure, the failure persists for pure states: the pure quantum cone is not described by complement symmetry and the balanced classical inequalities either. Section~\ref{sec:counterexample} obtains $\Psi$ as the coherent purification of a classical distribution on $A,B,C,D$ whose polymatroid dual violates Zhang--Yeung, and Remark~\ref{rem:witness} evaluates $Z_E(\Psi)\approx-2.879\times10^{-4}$ exactly. This answers the question of Cadney, Linden and Winter~\cite{cadney12} in the negative, and the family asked for in~\cite[Problem~7.5]{walter14} is a proper subfamily of the balanced classical inequalities.

The second theorem concerns pure bosonic Gaussian states. For them, in contrast, the R\'enyi-2 cone is described exactly by the classical Gaussian inequalities and complement symmetry.

\begin{theorem}[Pure R\'enyi-2 cone]\label{thm:pure}
\it For $N\ge2$,
\[
\Sigma^{\mathrm G,\mathrm{pure}}_{N,2}=\left\{s:\begin{array}{l}
s(\emptyset)=0,\quad s(\cA)=s(\cA^c)\ \text{for every }\cA,\\
\langle\boldsymbol c,s\rangle\ge0\ \text{for every Gaussian-valid }\boldsymbol c
\end{array}\right\}.
\]
\end{theorem}

Since SSA is Gaussian-valid, the right side consists of the set functions that satisfy the pure basic inequalities and every balanced inequality of classical Gaussian vectors.

\section{A five-party counterexample}\label{sec:counterexample}

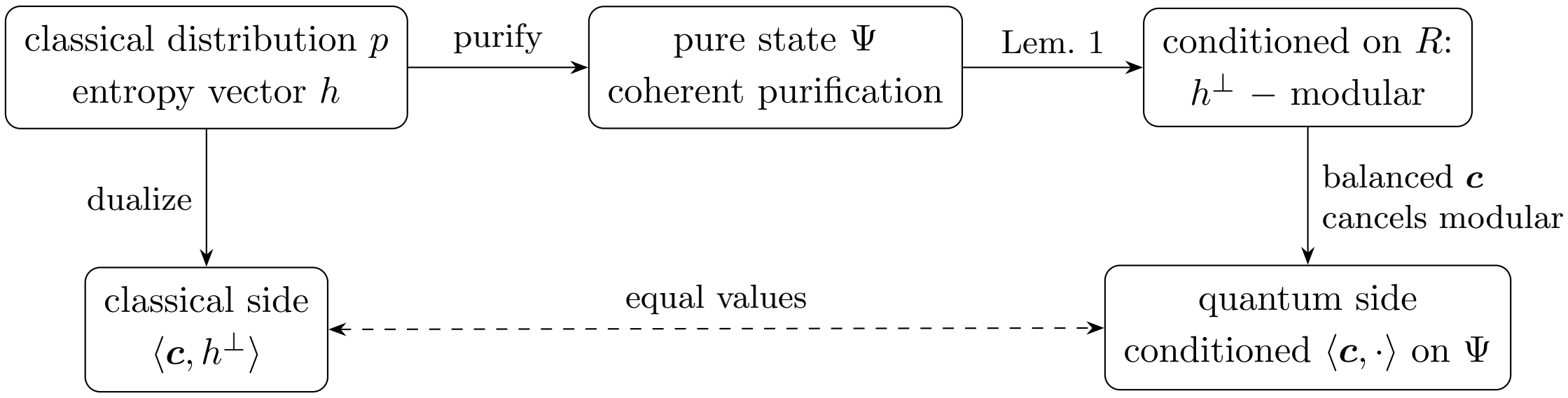
\begin{figure}[H]
\centering
\begin{tikzpicture}[box/.style={draw,rounded corners,align=center,inner sep=5pt,font=\small},>={Stealth},node distance=1.3cm and 1.7cm]
\node[box] (p) {classical distribution $p$\\[2pt] entropy vector $h$};
\node[box,right=of p] (psi) {pure state $\Psi$\\[2pt] coherent purification};
\node[box,right=of psi] (cond) {conditioned on $R$:\\[2pt] $h^\perp$ $-$ modular};
\node[box,below=of p] (cl) {classical side\\[2pt] $\langle\boldsymbol c,h^\perp\rangle$};
\node[box,below=of cond] (q) {quantum side\\[2pt] conditioned $\langle\boldsymbol c,\cdot\rangle$ on $\Psi$};
\draw[->] (p) -- node[above,font=\footnotesize]{purify} (psi);
\draw[->] (psi) -- node[above,font=\footnotesize]{Lem.~\ref{lem:purification}} (cond);
\draw[->] (p) -- node[left,font=\footnotesize]{dualize} (cl);
\draw[->] (cond) -- node[right,font=\footnotesize,align=left]{balanced $\boldsymbol c$\\cancels modular} (q);
\draw[<->,dashed] (cl) -- node[above,font=\footnotesize]{equal values} (q);
\end{tikzpicture}
\caption{The counterexample mechanism.}
\label{fig:roadmap}
\end{figure}

This section proves Theorem~\ref{thm:general}. The key is an exact map between entropy vectors (Lemma~\ref{lem:purification}): conditioned on its purifier, the entropy vector of a coherently purified classical distribution is the polymatroid dual of the classical entropy vector, plus a modular function. A balanced inequality cancels the modular function, so its value on the quantum side equals the value of its dual on the classical side, and a classical distribution that violates the dual of an inequality gives a quantum state that violates the inequality conditioned on the purifier. Figure~\ref{fig:roadmap} summarizes the argument; the classical input is a distribution of Wu, Liu and Kang \cite{wlk23} whose dual violates Zhang--Yeung.

For a coefficient vector $\boldsymbol c$, the version of $\langle\boldsymbol c,s\rangle\ge0$ \emph{conditioned} on a further party $R$ replaces each $s(\cA)$ by $s(\cA R)-s(R)$. It is balanced in the original parties and in $R$ whenever $\boldsymbol c$ is balanced; conditioning~\eqref{eq:zy} on $E$ gives $Z_E$. The \emph{coherent purification} of a classical distribution gives the party $R$ a copy of the outcome.

\begin{lemma}[Purification and duality]\label{lem:purification}
\it Let $p$ be the distribution of a finite-valued random vector $(X_1,\dots,X_N)$, with party $j$ holding $X_j$, and let $h(\cA)=H(X_{\cA})$ be its entropy vector. Let
\[
\ket{\Psi}=\sum_{\boldsymbol x}\sqrt{p(\boldsymbol x)}\,
\ket{x_1}_1\cdots\ket{x_N}_N\ket{\boldsymbol x}_R
\]
be its coherent purification, with orthonormal reference labels $\ket{\boldsymbol x}_R$, and write $H(\cA)_\Psi$ for the entropy of its reduced state on $\cA$. Then $H(R)_\Psi=h([N])$ and, for every $\cA\subseteq[N]$,
\[
H(\cA)_\Psi=h(\cA),\qquad
H(\cA R)_\Psi-H(R)_\Psi=h^\perp(\cA)-\sum_{j\in\cA}h(\{j\}),
\]
where $h^\perp(\cA)=h(\cA^c)-h([N])+\sum_{j\in\cA}h(\{j\})$ is the polymatroid dual of $h$ \cite{kaced18,wlk23}. Thus the entropy vector of $\Psi$ conditioned on $R$ is the dual of $h$ up to a modular function. Consequently, for every balanced $\boldsymbol c$,
\[
\langle\boldsymbol c,\cA\mapsto H(\cA R)_\Psi-H(R)_\Psi\rangle=\langle\boldsymbol c,h^\perp\rangle.
\]
\end{lemma}

\begin{proof}
\emph{Purification.} Tracing out $R$ gives the classical diagonal state. Purity then gives
\[
H(\cA)_\Psi=h(\cA),\qquad H(\cA R)_\Psi=h(\cA^c),\qquad H(R)_\Psi=h([N]).
\]
\emph{Duality.} Hence $H(\cA R)_\Psi-H(R)_\Psi=h(\cA^c)-h([N])=h^\perp(\cA)-\sum_{j\in\cA}h(\{j\})$. The function $\cA\mapsto\sum_{j\in\cA}h(\{j\})$ is modular, so for balanced $\boldsymbol c$
\[
\langle\boldsymbol c,\cA\mapsto H(\cA R)_\Psi-H(R)_\Psi\rangle=\langle\boldsymbol c,h^\perp\rangle-\Bigl\langle\boldsymbol c,\cA\mapsto\sum_{j\in\cA}h(\{j\})\Bigr\rangle\overset{\eqref{eq:modular}}{=}\langle\boldsymbol c,h^\perp\rangle.\qedhere
\]
\end{proof}

\begin{proof}[Proof of Theorem~\ref{thm:general}]
\emph{Classical input.} Wu, Liu and Kang give a distribution $p$ of four variables $A,B,C,D$ whose dual violates Zhang--Yeung: the left side of~\eqref{eq:zy} is negative at $h^\perp$ \cite{wlk23}. After relabeling, its variables take $3,2,2,3$ values and it has ten outcomes of positive probability; Remark~\ref{rem:witness} lists it and certifies the sign exactly.

\emph{Purification.} Let $\Psi$ be the coherent purification of $p$, with reference party $E$ of dimension ten. Since~\eqref{eq:zy} is balanced, Lemma~\ref{lem:purification}, with $R=E$, shows that $Z_E(\Psi)$ equals the left side of~\eqref{eq:zy} at $h^\perp$, which is negative.

\emph{Properties of $Z_E$.} It is balanced, since each conditional mutual information is. It is classical-valid: ordinary Zhang--Yeung holds for the conditional distribution given each value of $E$, and averaging over $E$ gives $Z_E\ge0$. It is nonbasic: take a set function on $A,B,C,D$ that satisfies the classical basic inequalities but violates Zhang--Yeung \cite{zhang98}, and extend it to $E$ by $s(\cA\cup\{E\})=s(\cA)$. The extension still satisfies the classical basic inequalities: deleting $E$ from every set turns each SSA or MO instance for the extension into one for the original function, or into $0\ge0$. On the extension, $Z_E$ equals the Zhang--Yeung expression, which is negative.
\end{proof}

\begin{remark}[Explicit witness]\label{rem:witness}
At parameter $1/500$ and after relabeling, the distribution of \cite{wlk23} has ten outcomes $\boldsymbol x_k$, written in the coordinate order $A,B,C,D$, with probabilities $p_k$; the pairs $(\boldsymbol x_k,500p_k)$ are $(0000,5)$, $(1000,1)$, $(1001,240)$, $(1100,3)$, $(2000,1)$, $(0110,5)$, $(1110,1)$, $(2010,3)$, $(2110,1)$ and $(2112,240)$, and $\ket\Psi=\sum_{k=1}^{10}\sqrt{p_k}\,\ket{\boldsymbol x_k}_{ABCD}\ket k_E$. Expanding $h^\perp$ in~\eqref{eq:zy},
\[
\begin{split}
Z_E(\Psi)={}&-h(AB)-h(C)+h(AC)+h(BC)-4h(D)+3h(AD)\\
&+3h(BD)-h(ABD)+3h(CD)-2h(ACD)-2h(BCD).
\end{split}
\]
All probabilities are multiples of $1/500$, so $500h(\cA)=500\log500-\sum_nn\log n$ over the masses $n$ of the marginal on $\cA$, scaled by $500$. Substituting and collecting prime factors gives
\[
Z_E(\Psi)=\frac1{500}\log\frac{3^{6}\,5^{1430}\,7^{28}\,241^{482}}{2^{402}\,13^{494}\,19^{494}\,61^{488}}\approx-2.879\times10^{-4},
\]
whose sign is the comparison of two integers with $2175$ decimal digits. The sign in \cite{wlk23} is established numerically; this comparison makes it exact.
\end{remark}

\begin{remark}[Other witnesses]\label{rem:cex_prior}
Any classical distribution whose dual violates a balanced classical inequality gives such a counterexample. We use the four-variable distribution of Wu, Liu and Kang \cite{wlk23}, the smallest example we know; Kaced gave an earlier five-variable example, based on a five-variable non-Shannon inequality \cite{kaced18,mmrv02}.
\end{remark}

\section{The pure R\'enyi-2 cone}\label{sec:boson}\label{sec:proof_pure}

To characterize the pure cone, we apply the connectivity map to classical log-determinant vectors. Squeezed states realize half of these connectivities, and half the connectivity map fixes every normalized complement-symmetric vector. The proof target is
\[
\Sigma^{\mathrm G,\mathrm{pure}}_{N,2}=\Gamma^{\mathrm G}_N\cap\bigl\{s:\ s(\cA)=s(\cA^c)\ \text{for every }\cA\bigr\},
\]
which is Theorem~\ref{thm:pure}, since $\Gamma^{\mathrm G}_N$ is the set of $s$ with $s(\emptyset)=0$ on which every Gaussian-valid $\boldsymbol c$ is nonnegative (Section~\ref{sec:profiles}).

The pure states in the next lemma are standard multimode squeezed states \cite{weedbrook12,serafini17}.

\begin{lemma}[Squeezed states]\label{lem:squeezed}
\it Let $\bK\succ0$ be real symmetric with blocks of sizes $d_1,\dots,d_N$, give party $j$ one mode per coordinate of its block, so $m_j=d_j$, and list the first coordinates of all modes before the second ones, so that $\bOm=\left(\begin{smallmatrix}\mathbf 0&\bI\\-\bI&\mathbf 0\end{smallmatrix}\right)$; reordering coordinates changes no entropy. Then $\bV=(1/2)(\bK\oplus\bK^{-1})$ is the covariance matrix of a pure Gaussian state, and its entropy vector is $H_2=\frac12(\ell_{\bK}+\ell_{\bK^{-1}})=\frac12\lambda_{\ell_{\bK}}$.
\end{lemma}

\begin{proof}
\emph{Purity.} Let $\mathbf S=\bK^{1/2}\oplus\bK^{-1/2}$. Then
\[
\mathbf S\bOm\mathbf S^\top=\begin{pmatrix}\mathbf 0&\bK^{1/2}\bK^{-1/2}\\-\bK^{-1/2}\bK^{1/2}&\mathbf 0\end{pmatrix}=\bOm,
\]
so $\mathbf S$ is symplectic, and $\bV=\mathbf S\bigl(\tfrac12\bI\bigr)\mathbf S^\top$ is in Williamson form with every symplectic eigenvalue equal to $1/2$. Hence $\bV$ satisfies~\eqref{eq:physical} and is the covariance matrix of a Gaussian state (Section~\ref{sec:bosons}). Its R\'enyi-2 entropy is $H_2([N])=\sum_k\log(2\cdot\tfrac12)=0$, that is, $\Tr\rho^2=1$, so the state is pure.

\emph{Entropy vector.} By Section~\ref{sec:bosons}, $H_2(\cA)=\frac12\log\det(2\bV_{\cA})$. The coordinates of the parties in $\cA$ are the first and second coordinates of their modes, so after reordering, $2\bV_{\cA}=\bK_{\cA}\oplus(\bK^{-1})_{\cA}$, and $H_2(\cA)=\frac12\bigl(\ell_{\bK}(\cA)+\ell_{\bK^{-1}}(\cA)\bigr)$. Jacobi's identity for the principal minors of an inverse matrix, $\det(\bK^{-1})_{\cA}=\det\bK_{\cA^c}/\det\bK$ \cite{hornjohnson13}, then gives
\[
H_2(\cA)=\frac12\bigl(\ell_{\bK}(\cA)+\ell_{\bK}(\cA^c)-\ell_{\bK}([N])\bigr)=\frac12\lambda_{\ell_{\bK}}(\cA).\qedhere
\]
\end{proof}

\begin{proof}[Proof of Theorem~\ref{thm:pure}]
\emph{Necessity.} The R\'enyi-2 entropy vector of a pure Gaussian state is complement symmetric, and it lies in $\Gamma^{\mathrm G}_N$ because $H_2=\frac12\ell_{2\bV}$ with $2\bV$ real positive definite (Section~\ref{sec:bosons}) \cite{grosswalter13}. Both properties pass to nonnegative combinations and limits.

\emph{Sufficiency.} Let $s$ be complement symmetric with $\langle\boldsymbol c,s\rangle\ge0$ for every Gaussian-valid $\boldsymbol c$. Complement symmetry gives $s(\cA^c)=s(\cA)$ and $s([N])=s(\emptyset)=0$, so $\lambda_s(\cA)=s(\cA)+s(\cA^c)-s([N])=2s(\cA)$, that is,
\[
s=\tfrac12\lambda_s.
\]
Moreover, the coefficient vectors valid on $\Gamma^{\mathrm G}_N$ are by definition the Gaussian-valid ones, and $\langle\boldsymbol c,s\rangle\ge0$ for all of them, so $s\in\Gamma^{\mathrm G}_N$ (Section~\ref{sec:profiles}). As $\Gamma^{\mathrm G}_N$ is the closed convex cone generated by the functions $\ell_{\bK}$, $s=\lim_nf_n$ with finite sums
\[
f_n=\sum_i\gamma_{n,i}\,\ell_{\bK_{n,i}},\qquad\gamma_{n,i}\ge0,\quad\bK_{n,i}\succ0.
\]
The $f_n$ need not be complement symmetric. Half the connectivity map $f\mapsto\frac12\lambda_f$ is linear and continuous, so
\[
s=\tfrac12\lambda_s=\lim_n\tfrac12\lambda_{f_n}=\lim_n\sum_i\gamma_{n,i}\,\tfrac12\lambda_{\ell_{\bK_{n,i}}}.
\]
By Lemma~\ref{lem:squeezed}, each $\frac12\lambda_{\ell_{\bK_{n,i}}}$ is the R\'enyi-2 entropy vector of the pure state with covariance matrix $\frac12(\bK_{n,i}\oplus\bK_{n,i}^{-1})$. So the same $s$ that is a limit of the classical $f_n$ is also a limit of nonnegative combinations of pure Gaussian entropy vectors, and $s\in\Sigma^{\mathrm G,\mathrm{pure}}_{N,2}$ because this cone is closed.
\end{proof}

With the restriction map of Section~\ref{sec:bosons}, Theorem~\ref{thm:pure} gives the description of $\Sigma^{\mathrm G}_{N-1,2}$ in Section~\ref{sec:intro_answers}.

\section{Conclusion}\label{sec:discussion}\label{sec:conclusion}

Table~\ref{tab:levels} places our results among comparisons between quantum and classical classes. It distinguishes two levels: \emph{transfer}, where the quantum class satisfies every balanced inequality of the classical one, and an \emph{exact cone}, an H representation of the cone itself by basic inequalities and a balanced family.

\begin{table}[H]
\centering\small
\renewcommand{\arraystretch}{1.2}
\begin{tabular}{@{}>{\raggedright\arraybackslash}p{5.2cm}>{\raggedright\arraybackslash}p{3.4cm}>{\raggedright\arraybackslash}p{6.4cm}@{}}
\toprule
Quantum vs classical class & Transfer & Exact cone\\\midrule
CSS states vs linear ranks over $\mathbb F_q$ & Yes (App.~\ref{app:css}) & Yes: pure cone (App.~\ref{app:css}, \cite{songcao26}); mixed cone by restriction\\ \hdashline
Bosonic Gaussian, R\'enyi-2, vs classical Gaussian & Yes \cite{grosswalter13} & Yes: pure cone (Thm.~\ref{thm:pure}); mixed cone by restriction\\ \hdashline
General states vs classical distributions, $N\ge5$ & No (Thm.~\ref{thm:general}) & Open\\ \midrule
\multicolumn{3}{@{}l}{Classical analogues}\\ \midrule
Differential vs discrete entropy & Yes \cite{chan03} & Yes: $\Gamma^{\mathrm{diff}}_N=\overline{\overline{\Gamma}{}^{*}_N+\cM_N}$ \cite{chan03}\\ \hdashline
Classical Gaussian vs differential entropy & Yes \cite{chan03} & No: $\Gamma^{\mathrm G}_N\subsetneq\Gamma^{\mathrm{diff}}_N$ for $N\ge4$ (App.~\ref{app:classical})\\
\bottomrule
\end{tabular}
\caption{Two levels of comparison between entropy classes; the classical analogues are shown for reference.}
\label{tab:levels}
\end{table}

Two mechanisms run through the table. The first is a \emph{compatible representation}: a single classical object whose marginals give all the quantum marginal entropies at once. For bosonic Gaussian states at order two it is the covariance matrix: its principal blocks give every marginal, and $H_2=\frac12\ell_{2\bV}$ is a classical log-determinant function, so every balanced classical inequality transfers \cite{grosswalter13}. For a general state, reduced states are partial traces, and a spectral formula for each marginal separately supplies no common object.

The second mechanism is \emph{polymatroid duality}, and it governs the remaining entries. Exact cones arise where duality is realized within the class: by dual codes for CSS states (Appendix~\ref{app:css}) and by Jacobi's identity for Gaussian states (Appendix~\ref{app:classical}). To our knowledge, the Gaussian entry, the cone of pure Gaussian R\'enyi-2 entropy vectors, had not been described before; it is explicit for $N\le3$, since for three classical Gaussian vector variables the balanced Gaussian-valid inequalities are the classically basic ones \cite[Theorem~5]{shadbakht11}. For general $N$, Theorem~\ref{thm:pure} describes the pure cone in terms of the classical Gaussian cone. Transfer fails where a quantum purifier realizes a duality that the classical class lacks (Theorem~\ref{thm:general}), and the Gaussian cone differs from the differential-entropy cone because Gaussian vectors are closed under duality and general ones are not (Appendix~\ref{app:classical}). Duality is not needed for transfer itself.

\appendix
\section{Linear ranks and CSS states}\label{app:css}

This appendix proves the H representations of the rank cone and of the pure CSS cone stated in the introduction, over every finite field $\mathbb F_q$. They follow readily from the stabilizer entropy results of \cite{lmrw13,grosswalter13}. We include the short proof because the same half-connectivity map gives the pure Gaussian cone in Section~\ref{sec:proof_pure}.

Fix a prime power $q$ and normalize $s(\emptyset)=0$. We use the matrix $\bG$, its rank function $r$ and the CSS state $\ket\bG$ of Section~\ref{sec:intro_question}, with entropies in units of $\log q$, so $\bG$ has $k=r([N])$ rows. With $U_j$ the column space of $\bG_{\{j\}}$ and $U_{\cA}=\sum_{j\in\cA}U_j$, $r(\cA)=\dim U_{\cA}$, so rank functions are the dimension functions of $N$ subspaces of a vector space over $\mathbb F_q$. The CSS entropy is the dimension of an intersection instead of a sum:
\[
H(\cA)=\lambda_r(\cA)=\dim U_{\cA}+\dim U_{\cA^c}-\dim(U_{\cA}+U_{\cA^c})=\dim(U_{\cA}\cap U_{\cA^c}).
\]
Classical entropy is the rank of what $\cA$ sees, and quantum entropy the rank of what $\cA$ shares with $\cA^c$ \cite{sun25mds}. Let $\Gamma^{\mathrm L}_N$ be the closed convex cone generated by the rank functions, call $\boldsymbol c$ \emph{rank-valid} if $\langle\boldsymbol c,s\rangle\ge0$ for every $s\in\Gamma^{\mathrm L}_N$, and let $\Sigma^{\mathrm{CSS}}_N$ be the closed convex cone generated by the entropy vectors of pure CSS states. For a set function $s$, the conditional notation of Section~\ref{sec:intro_question} gives $s(j\mid j^c)=s([N])-s(j^c)$.

The same balanced rank-valid family enters the two descriptions, with monotonicity for ranks and complement symmetry for pure CSS states.

\begin{proposition}[Linear ranks and CSS states]\label{prop:css}
\it For $N\ge2$,
\begin{align}
\Gamma^{\mathrm L}_N&=\bigl\{s:\ s\ \text{monotone, and } \langle\boldsymbol c,s\rangle\ge0\ \text{for every balanced rank-valid } \boldsymbol c\bigr\},\label{eq:rank_H}\\
\Sigma^{\mathrm{CSS}}_N&=\bigl\{s:\ s(\cA)=s(\cA^c)\ \text{for every }\cA,\ \text{and } \langle\boldsymbol c,s\rangle\ge0\ \text{for every balanced rank-valid } \boldsymbol c\bigr\}.\label{eq:css_H}
\end{align}
\end{proposition}

A lemma prepares the proof. It removes from each $U_j$ the part not shared with the other parties.

\begin{lemma}[Tightening]\label{lem:tight}
\it For every rank function $r$, the set function $\cA\mapsto r(\cA)-\sum_{j\in\cA}r(j\mid j^c)$ is a rank function over the same field.
\end{lemma}

\begin{proof}
Fix $j$. Restrict the ambient space to $U_{[N]}$. Since $\dim U_j-\dim(U_j\cap U_{j^c})=r([N])-r(j^c)=r(j\mid j^c)$, a basis of $U_{j^c}$ extends by $r(j\mid j^c)$ vectors of $U_j$ to a basis of $U_{[N]}$, so we may assume
\[
U_{j^c}=\mathbb F_q^{r(j^c)}\oplus\{\boldsymbol 0\},\qquad U_j=W_j\oplus\mathbb F_q^{r(j\mid j^c)},\qquad W_j\subseteq\mathbb F_q^{r(j^c)}.
\]
A change of basis preserves the dimension of every sum, and every other $U_l$ lies in the first summand. Replacing $U_j$ by $W_j\oplus\{\boldsymbol 0\}$ therefore decreases $r(\cA)$ by $r(j\mid j^c)$ exactly when $j\in\cA$. For $l\ne j$, both $r([N])$ and $r(l^c)$ decrease by the same amount, so $r(l\mid l^c)$ is unchanged. Applying this operation to every party in turn gives the claim.
\end{proof}

\begin{proof}[Proof of Proposition~\ref{prop:css}]
\emph{Rank cone, necessity.} Rank functions are monotone and, by definition, satisfy every balanced rank-valid inequality; both properties pass to nonnegative combinations and limits.

\emph{Rank cone, sufficiency.} Let $s$ be in the right side of~\eqref{eq:rank_H}, and let $\boldsymbol c$ be rank-valid; it need not be balanced, and we split off its unbalanced part as monotonicity inequalities. Write $\beta_j=\sum_{\cA\ni j}c_{\cA}$ for its balance coefficient at party $j$. For the subspaces $U_j=\mathbb F_q$ and $U_l=\{\boldsymbol 0\}$ for $l\ne j$, the rank function is $\cA\mapsto\mathbf 1[j\in\cA]$, and pairing $\boldsymbol c$ with it gives $\beta_j\ge0$. Define $\boldsymbol c'$ by $\langle\boldsymbol c',f\rangle=\langle\boldsymbol c,f\rangle-\sum_j\beta_j\,f(j\mid j^c)$ for every set function $f$; since $f(j\mid j^c)=f([N])-f(j^c)$ has balance coefficient $1$ at party $j$ and $0$ elsewhere, this removes the imbalance of $\boldsymbol c$, so $\boldsymbol c'$ is balanced, and it is rank-valid because, for every rank function $r$, $\langle\boldsymbol c',r\rangle$ is the value of $\boldsymbol c$ at the rank function of Lemma~\ref{lem:tight}. Both terms of $\langle\boldsymbol c,s\rangle=\langle\boldsymbol c',s\rangle+\sum_j\beta_j\,s(j\mid j^c)$ are nonnegative, so $\langle\boldsymbol c,s\rangle\ge0$, and $s\in\Gamma^{\mathrm L}_N$ (Section~\ref{sec:profiles}).

\emph{CSS cone, necessity.} The entropy vector $\lambda_r$ of a CSS state is complement symmetric, and it lies in $\Gamma^{\mathrm L}_N+\cM_N$ because $\lambda_r(\cA)=r(\cA)+r^\perp(\cA)-\sum_{j\in\cA}r(\{j\})$, where the polymatroid dual $r^\perp$ of Lemma~\ref{lem:purification} is the rank function of the dual code up to a modular term \cite{oxley11}; see also \cite{lmrw13,grosswalter13}. Both properties pass to nonnegative combinations and limits, and every balanced rank-valid $\boldsymbol c$ is nonnegative on $\Gamma^{\mathrm L}_N+\cM_N$ by~\eqref{eq:modular}.

\emph{CSS cone, sufficiency.} Let $s$ be complement symmetric with $\langle\boldsymbol c,s\rangle\ge0$ for every balanced rank-valid $\boldsymbol c$. Complement symmetry gives $s(\cA^c)=s(\cA)$ and $s([N])=s(\emptyset)=0$, so $\lambda_s=2s$, that is, $s=\frac12\lambda_s$. A coefficient vector is nonnegative on $\cM_N$ exactly when it is balanced, so the balanced rank-valid ones are those valid on $\Gamma^{\mathrm L}_N+\cM_N$, and $s\in\overline{\Gamma^{\mathrm L}_N+\cM_N}$ (Section~\ref{sec:profiles}): $s=\lim_nf_n$, with each $f_n$ a nonnegative combination of rank functions plus a modular function. Half the connectivity map is linear and continuous and vanishes on modular functions, so $s=\frac12\lambda_s=\lim_n\frac12\lambda_{f_n}$, where each $\frac12\lambda_{f_n}$ is a nonnegative combination of halves of CSS entropy vectors $\lambda_r$. Hence $s\in\Sigma^{\mathrm{CSS}}_N$.
\end{proof}

Mixed CSS states on $N-1$ parties are reductions of pure CSS states on $N$ parties, so their closed convex cone is the restriction of $\Sigma^{\mathrm{CSS}}_N$, and every balanced rank-valid inequality holds for them by~\eqref{eq:css_H}. Conversely, every rank function of $N-1$ parties, given by a matrix $\bG'$ with $k$ rows, is a mixed CSS entropy vector: with $\bG=(\bG'\mid\bI_k)$, the identity block at party $N$ makes $r(\cA^c)=r([N])$ for $\cA\subseteq[N-1]$, so $\lambda_r(\cA)=\operatorname{rank}\bG'_{\cA}$. Hence all CSS states and linear ranks have the same balanced inequalities.

For $q$ prime, pure stabilizer states and CSS states generate the same closed convex cone \cite[Proposition~2]{songcao26}. Proposition~\ref{prop:css} therefore also describes the closed convex cone generated by the entropy vectors of pure stabilizer states of prime local dimension.

\section{Classical Gaussian vectors and differential entropy}\label{app:classical}

This appendix compares classical Gaussian vectors with all continuous random vectors. Let $\Gamma^{\mathrm{diff}}_N$ be the closed convex cone generated by the differential entropy vectors of continuous random vectors with $N$ parties whose nonempty marginal differential entropies are finite. By Chan's theorem, $\Gamma^{\mathrm{diff}}_N=\overline{\overline{\Gamma}{}^{*}_N+\cM_N}$ (Table~\ref{tab:levels}), and $\Gamma^{\mathrm G}_N\subseteq\Gamma^{\mathrm{diff}}_N$, since $\Gamma^{\mathrm G}_N$ is generated by Gaussian differential entropy vectors (Section~\ref{sec:gausscone}). Write $s^\perp(\cA)=s(\cA^c)-s([N])+\sum_{j\in\cA}s(\{j\})$ for the polymatroid dual, as in Lemma~\ref{lem:purification}, and, for a coefficient vector $\boldsymbol c$, let $\boldsymbol c^\perp$ be defined by $\langle\boldsymbol c^\perp,s\rangle=\langle\boldsymbol c,s^\perp\rangle$.

\begin{proposition}[Duality and strict inclusion of the Gaussian entropy cone]\label{prop:gauss_diff}
\it $\Gamma^{\mathrm G}_N$ is closed under polymatroid duality, while $\Gamma^{\mathrm{diff}}_N$ is not for $N\ge4$. Hence $\Gamma^{\mathrm G}_N\subsetneq\Gamma^{\mathrm{diff}}_N$ for $N\ge4$, and the dual Zhang--Yeung inequality is Gaussian-valid but not classical-valid.
\end{proposition}

Lami, Hirche, Adesso and Winter~\cite[Sec.~I, p.~7554]{lami17} recorded the conjecture that the linear entropy inequalities of jointly Gaussian vectors coincide with those of general differential entropy for every number of parties, that is, $\Gamma^{\mathrm G}_N=\Gamma^{\mathrm{diff}}_N$. Proposition~\ref{prop:gauss_diff} disproves this conjecture for $N\ge4$.

\begin{proof}[Proof of Proposition~\ref{prop:gauss_diff}]
\emph{Gaussian.} For $\bK\succ0$, Jacobi's identity $\log\det(\bK^{-1})_{\cA}=\log\det\bK_{\cA^c}-\log\det\bK$ gives
\[
\ell_{\bK}^\perp(\cA)=\ell_{\bK^{-1}}(\cA)+\sum_{j\in\cA}\ell_{\bK}(\{j\}),
\]
a log-determinant function plus a modular one, so $\ell_{\bK}^\perp\in\Gamma^{\mathrm G}_N$. As $s\mapsto s^\perp$ is linear and continuous, it maps $\Gamma^{\mathrm G}_N$ into itself.

\emph{Differential.} For the distribution $p$ of Wu, Liu and Kang, listed in Remark~\ref{rem:witness}, its entropy vector $h$ satisfies $h\in\overline{\Gamma}{}^{*}_N\subseteq\Gamma^{\mathrm{diff}}_N$, while $h^\perp$ violates Zhang--Yeung \cite{wlk23}. Zhang--Yeung is balanced and classical-valid, hence valid on $\Gamma^{\mathrm{diff}}_N$, so $h^\perp\notin\Gamma^{\mathrm{diff}}_N$. Adding parties with trivial variables extends this to every $N\ge4$.

\emph{Consequences.} The two cones differ, since one is closed under duality and the other is not, so the inclusion $\Gamma^{\mathrm G}_N\subseteq\Gamma^{\mathrm{diff}}_N$ is strict. With $\boldsymbol c$ the Zhang--Yeung coefficient vector, $\langle\boldsymbol c^\perp,s\rangle=\langle\boldsymbol c,s^\perp\rangle$ is nonnegative on $\Gamma^{\mathrm G}_N$ by the first step and negative at $h$.
\end{proof}

\bibliography{gaussian_balanced_refs}

\end{document}